\documentclass[aps,pra,twocolumn,showpacs,superscriptaddress,10pt, nolongbibliography]{revtex4-2}

\usepackage[sort&compress]{natbib}
\usepackage{scalerel}
\usepackage{caption}
\usepackage[normalem]{ulem}
\usepackage{xcolor}
\usepackage{bm}
\usepackage{amsmath}
\usepackage{amsfonts}
\usepackage{amssymb}
\usepackage{graphicx}
\usepackage{subfigure}
\usepackage{mathtools}
\usepackage{physics}
\usepackage{dsfont}
\usepackage{float}
\usepackage{lmodern}
\usepackage[many]{tcolorbox}
\usepackage{empheq}
\usepackage{cleveref}
\usepackage{textcomp}
\usepackage{mathtools}
\usepackage{ragged2e}
\newcommand{\scs}{\scriptscriptstyle}

\begin{document}
\title{Topologically robust unidirectionally guided resonance}
\author{Rashid G. Bikbaev}
\affiliation{LV Kirensky Institute of Physics, Federal Research Centre KSC SB RAS, 660036, Krasnoyarsk, Russia}
\affiliation{School of Engineering Physics and Radio Electronics, Siberian Federal University, 660041, Krasnoyarsk, Russia}
\author{Pavel S. Pankin}
\affiliation{School of Physics and Engineering, ITMO University, St. Petersburg 197101, Russia}
\author{Dmitrii N. Maksimov}
\affiliation{LV Kirensky Institute of Physics, Federal Research Centre KSC SB RAS, 660036, Krasnoyarsk, Russia}
\affiliation{School of Engineering Physics and Radio Electronics, Siberian Federal University, 660041, Krasnoyarsk, Russia}
\affiliation{IRC SQC, Siberian Federal University, 660041, Krasnoyarsk, Russia}

\date{\today}

\begin{abstract}
We investigated leaky modes in an all-dielectric system consisting of a diffraction grating atop a finite-thickness Bragg reflector. We demonstrate a unidirectionally guided resonance radiating towards the reflector. The unidirectionally guided resonance is pinned between two topologically protected zero reflection points, which renders it robust against parameter variations, given that the symmetry of the supporting system is preserved. The coupling asymmetry is shown to scale exponentially with the number of Bragg bilayers. These findings relax fabrication precision constraints while offering a tunable parameter window to tailor the frequency and momentum of unidirectionally guided resonances in nanophotonic devices. 
\end{abstract}
\maketitle

{\it Introduction} --
Unidirectionally guided resonance (UGR) is a peculiar type of leaky mode on a periodic metasurface that is characterized by a highly asymmetric radiation pattern. Unlike bound states in the continuum (BICs) \cite{Hsu16}, which are decoupled from the outgoing channels on both sides of the metasurface, a UGR is decoupled only from a single side. Since their discovery in nanophotonics \cite{yin2020observation}, UGRs have attracted significant attention due to numerous possible applications that require asymmetric coupling between the resonant mode and outgoing waves \cite{Zhang2021, Zhang2022, Xu2023, hidalgo2025cloaked, wu2026controlling, xu2023high}. These applications include unidirectional couplers \cite{Wang2025a, Wang2024a}, lasers \cite{fang2025abnormal}, emitters \cite{Choi2025}, absorbers \cite{Xu2023a}, and polarization converters \cite{Han2025}.
More recently, URGs were reported in acoustic \cite{Li2023} and liquid-crystalline systems \cite{Pankin2025}.
From a topological point of view, UGRs can be engineered by tuning structural parameters to merge two half-integer polarization singularities \cite{ Yin2023,  Wang2025b}. Thus, the major obstacle in designing and fabricating supporting structures for UGRs is that UGRs form a continuous curve in a plane of two structural parameters \cite{yin2020observation, xu2023high, Zhuang2024, yuan2025parametric, Zheng2025}, and, therefore, are unstable to random variations in either of them. One possible solution for synthesizing stable resonant modes with highly asymmetric coupling is the application of glide-symmetric bilayer metasurfaces, which entails significant fabrication challenges \cite{Choi2025}. 

\begin{figure}
    \centering
    \includegraphics[width=0.75\linewidth]{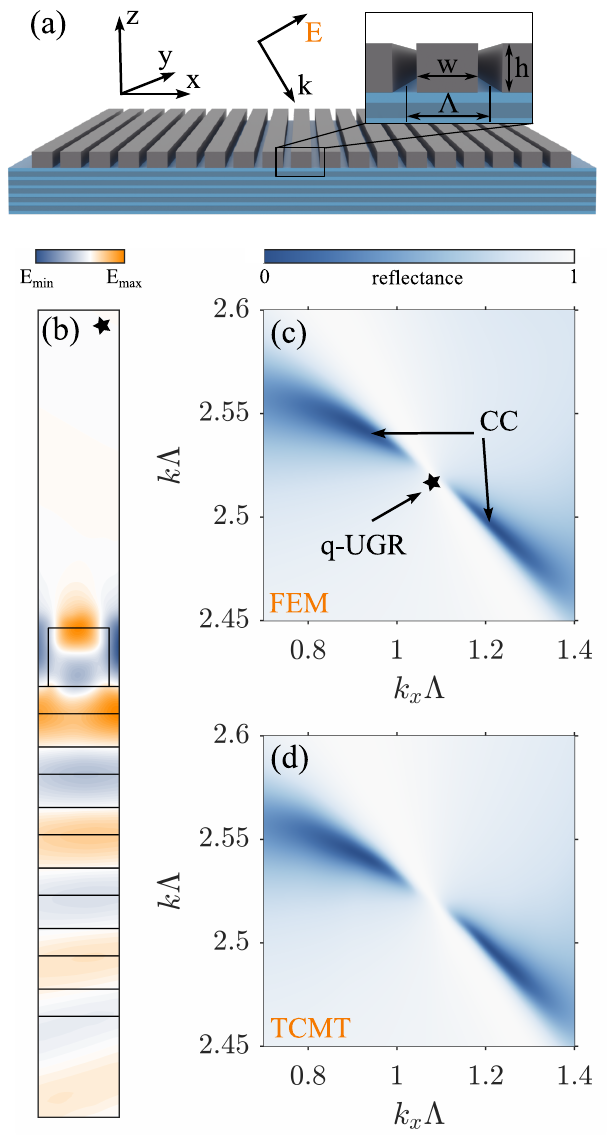}
    \caption{UGR in all-dielectric metasurface. (a) Sketch of the system. The bars of the grating are made of dielectric with $\varepsilon=7.84$.
 The Bragg reflector is made of $N$ bilayers. Each bilayer consists of two layers with the thicknesses $a = 0.4125\Lambda$ and $b=0.3375\Lambda$ and permittivities $\varepsilon_a=4.16$ and $\varepsilon_b=2.07$ numbered from the top. (b) The eigenmode field profile for the quasi-UGR with $k\Lambda = 2.520,~k=\omega/c$ and $k_0\Lambda$ = 1.078; $W = 0.75\Lambda$, $h = 0.725\Lambda$, $N = 5$. (c)~Reflectance $R=|r(k_x,k)|^2$ calculated with the FEM with the spectral positions of the UGR and the CC-points indicated by arrows.  (d) Reflectance obtained with the TCMT from Eq.~\eqref{R_TCMT}; 
    $ \omega_0\Lambda/c \simeq 0.997 + 0.0650\,\eta + 0.0678\,\eta^2 + 0.107\,\eta^3$, $ \gamma\Lambda/c \simeq 0.00146 - 0.00192\,\eta + 0.0483\,\eta^2 + 0.0195\,\eta^3$, $\alpha \simeq 6.48\,\eta + 0.695\,\eta^2 - 57.8\,\eta^3$, $\tau \simeq 0.235 + 0.365\,\eta + 0.0416\,\eta^2 - 3.06\,\eta^3$, where $\eta = \Lambda(k_x-k_{0})$. 
      }
        \label{Fig1}
\end{figure}

In this work, we propose a solution for the problem of parametric stability of the UGR. We consider a metasurfase in the form of a dielectric grating with period $\Lambda$ placed on top of a finite-thickness
Bragg reflector assembled of $N$ bilayers, as shown in Fig.~\ref{Fig1}~(a). The optical and geometric parameters of the metasurfaces are given in the caption. We focus on $p$-wave scattering with the axis of periodicity of the grating parallel to the plane of incidence. In what follows, we are going to demonstrate that a photonic system of this type can support a UGR, that remains robust to variation of parameters given that the symmetry of the system is preserved.

{\it Scattering spectrum} -- 
The starting point of the analysis is the generic expression for the scattering spectrum for an isolated resonance on a metasurface with $C^z_{2v}$ symmetry that was obtained in our previous work \cite{Maksimov2025a}. In the framework of temporal coupled-mode theory (TCMT), it was shown that the complex reflection coefficient $r$ is given by the expression below
\begin{equation}\
\!r(\omega)\!=\!\rho\!+\!
\frac{\gamma\left[\tau\cos\alpha\!-\!i(1\!+\!\rho)\sin\alpha\right]^2}
{(1\!+\!\rho)\left[i(\omega_0-\omega)+\gamma\right]},
\label{R_TCMT}
\end{equation}
where $\omega$ is the incident frequency, $\omega_0$ is the resonant frequency, $\gamma$ is the radiation decay rate, $\alpha \in [-\pi/2, \pi/2]$ is the asymmetry parameter emerging from the absence of $z\rightarrow -z$ mirror symmetry, $\tau\in[-1 ,1]$, and $\rho=\sqrt{1-\tau^2}$. Note that $\rho$ plays the role of the background scattering amplitude. The quantities $\omega_0, \gamma, \alpha,$ and $\tau$ are dependent on the wavevector $k_x$ aligned with the axis of periodicity, i.e. with the  $x$-axis in Fig.~\ref{Fig1}~(a). 
The coupling of the resonant modes to the upper and the lower half-spaces can be described by the coupling constants $d_{\rm u}$ and $d_{\rm d}$, respectively. As shown in \cite{Fan03}, the two constants satisfy $|d_{\rm u}|^2+|d_{\rm d}|^2=2\gamma$. According to \cite{Maksimov2025a}, the following formulas can be written for the squared absolute values of the coupling constants
\begin{align}\label{coupl}
& |d_{\rm u}|^2=\frac{\gamma}{1+\rho}\left[\tau^2 \cos^2{\alpha}+(1+\rho)^2\sin^2\alpha\right], \notag \\
& |d_{\rm d}|^2=\frac{\gamma}{1+\rho}\left[(1+\rho)^2 \cos^2{\alpha}+\tau^2\sin^2\alpha\right],
\end{align}
which correspond to the energy lost to the corresponding channels per unit of time. 
It directly follows from Eq.~\eqref{coupl} that the condition for a UGR decoupled from the upper half-space is as follows
\begin{align}\label{cond}
& \alpha=0, \nonumber \\ 
&\tau=0.
\end{align}
Equation~\eqref{cond} 
immediately explains our motivation for choosing a Bragg reflector for the metasurface substrate, since increasing the number of bilayers in the reflector automatically suppresses forward scattering $\tau=0$ in the limit $N\rightarrow \infty$. 
Our numerical simulation based on the finite-element method (FEM) showed that for $N=5$ the metasurface supports a quasi-UGR, which is shown in Fig.~\ref{Fig1}~(b). One can see from Fig.~\ref{Fig1} that the radiation losses are dominant in the downward direction. The scattering spectrum calculated with FEM is shown in Fig.~\ref{Fig1}~(c). The TCMT fit is demonstrated in Fig.~\ref{Fig1}~(d). The TCMT fit resulted in $\tau^2(k_{0})=0.0552$ and $\alpha(k_{0})=0$ at the quasi-UGR wave vector $k_{0}$, which does not ideally meet the second condition in Eq.~\eqref{cond}, resulting in residual coupling to the upper half-space $|d_{\rm u}|^2={0.028\gamma}$. This coupling can be suppressed in the limit $N\rightarrow\infty$. The asymptotic behavior of the coupling and the radiation decay rate are to be discussed later in the text.

{\it Critical coupling vortex} -- In addition to the quasi-UGR the reflectance spectrum also exhibits two points of zero reflection $r(k_x,\omega)=0$. Further on, these points will be termed critical coupling points (CC-points). According to Eq.~\eqref{R_TCMT} these points occur if
\begin{align}
& \omega=\omega_c, \nonumber \\
&\omega_c=\omega_0(k_c)\pm\frac{\gamma(k_c)\tau(k_c)}{\rho(k_c)}, \nonumber \\
& \alpha(k_c)=\pm\frac{\pi}{4},
\end{align}
where $k_c$ is the value of $k_x$ in the CC-point. Note that the spectral positions of the CC-points are slightly shifted from the resonance center-frequency due to the residual background transmission $\tau\neq0$. One remarkable feature of the CC-points is that they possess a topological charge \cite{Bikbaev21}, which can be defined as the winding number of the reflection phase
\begin{equation}\label{charge_def}
q=\frac{1}{2\pi}\oint_C\nabla\arg(r)\cdot d\mathbf{l},
\end{equation}
where $C$ is a closed loop around the CC-point in $k_x,\omega$-space. After applying Taylor expansions of $\omega_0(k_x),~\gamma(k_x),~\alpha(k_x),~\tau(k_x)$ in the CC-point in Eq.~\eqref{R_TCMT} and directly substituting the result into the definition of the topological charge, one finds
\begin{equation}
q=\operatorname{sgn}[\alpha(k_c)\alpha'(k_c)].
\end{equation}
The CC-points are thus topologically robust. Under the variation of parameters preserving $C^z_{2v}$ symmetry, the reflection coefficient is always given by Eq.~\eqref{R_TCMT}, and the CC-points migrate to neighboring positions where the condition $\alpha(k_c)=\pm\pi/4$ is satisfied. The only possible scenario for critical coupling to disappear is the merging of two vortices with opposite $q$ and the same $\alpha$. Two vortices with opposite $\alpha$ cannot merge under the condition that $\alpha$ is a continuous function.

{\it Topologically pinned UGR} -- Let us assume that there exist two CC-points with the opposite $\alpha$. According to the intermediate value theorem, given the assumption that $\alpha$ is continuous, there exists a point where $\alpha=0$. This point corresponds to the quasi-UGR depicted in Fig.~\ref{Fig1}~(c). Thus, the quasi-UGR can be pinned between two critical coupling points and also remains robust to perturbations preserving the $C^z_{2v}$ symmetry. Notice though, that the first UGR condition $\tau=0$ is not exactly fulfilled and can only be guaranteed in the case of ideal mirror $N=\infty$. In this case, however, the resonance also decouples from the lower half-space transforming to a BIC. Therefore, the presented approach for UGR engineering only makes sense if the mode transforms to a UGR asymptotically faster than to a BIC. According to Eq.~\eqref{coupl} the squared absolute value of the vanishing coupling coefficient in the topologically pinned quasi-UGR point is given by
\begin{equation}\label{coup2}
|d_{\rm u}|^2=\gamma\frac{\tau^2}{1+\rho}.
\end{equation}
At the same time it is known that the transmittance of the Bragg reflector drops exponentially with the number of bilayers, see e.g. \cite{born1964principles}. Thus, one expect the following asymptotic behavior of the coupling coefficient in the limit $N\rightarrow\infty$
\begin{equation}\label{lim}
|d_{\rm u}|^2=\gamma Be^{-\kappa N},
\end{equation}
where the real valued constants $B,\kappa>0$ are determined by the structure of the Bragg reflector. Therefore, the qusi-UGR transforms to a UGR proper exponentially faster than to a BIC permitting a parametric window for optimization design.

\begin{figure}[t]
    \centering
    \includegraphics[width=0.99\linewidth]{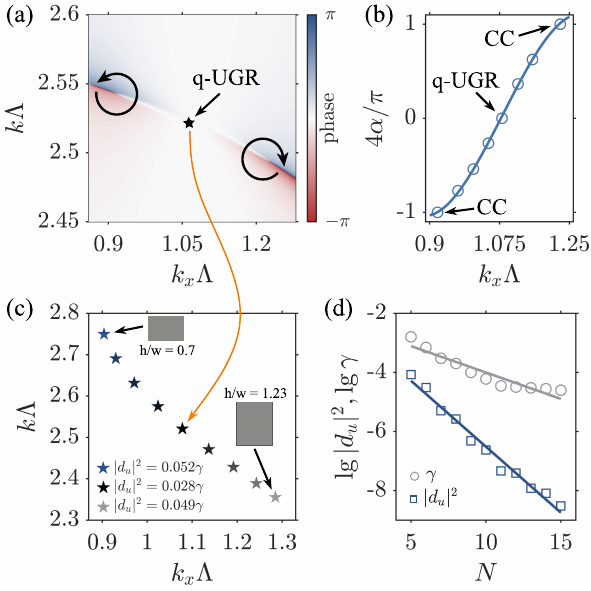}
    \caption{Topologically pinned UGR, same parameters as in Fig.~\ref{Fig1}. (a) The phase of the reflection coefficients in $k_x, \omega$-space. (b) $\alpha$ as a function of $k_x$ between the two CC-points. (c) Spectral position of the UGR under variation of bar height $h$ while the other parameters are fixed. (d) Asymptotic behavior of $\gamma$ and $|d_{\scs{\rm u}}|^2$ with increasing number of bilayers $N$ in the Bragg reflector.}
    \label{Fig2}
\end{figure}
\

Our findings are exemplified in Fig.~\ref{Fig2}. In Fig.~\ref{Fig2}~(a) we show the phase of the reflection coefficient and the contour lines of the phase gradient. The CC-points are visible as phase singularities with opposite winding numbers. In Fig.~\ref{Fig2}~(b) we demonstrated the dependence $\alpha(k_x)$ between the two polarization vortices $\alpha=\pm\pi/4$ with the same TCMT fit as in the caption to Fig.~\ref{Fig1}. One can see that $\alpha$ varies between $-\pi/2$ and $\pi/2$ in the CC-points. The stability of the quasi-UGR with respect to variation in the geometric parameters is shown in Fig.~\ref{Fig2}~(c), where we demonstrate the position of the point $\alpha(k_x)=0$ in $k_x, \omega$-space under variation in the height of the dielectric bars, demonstrating the stability of the quasi-UGR. The asymmetry of the quasi-UGR can be characterized by   the ratio of  the squared absolute value of the coupling constant to the radiation decay rate, $|d_{\scs{\rm u} }|^2/\gamma$. The numbers are presented in Fig.~\ref{Fig2}~(c) for the center-point and the two end points. Notice, that the asymmetry ratio, albeit remaining small, increases somewhat at the ends of the  curve. This is because the spectral position of the quasi-UGR becomes detuned from the center of the Bragg mirror stop-band and the mirror becomes less efficient.  Finally, Fig.~\ref{Fig2}~(d) illustrates the asymptotic behavior of $\gamma$ and $|d_{\scs{\rm u} }|^2$. One can see in Fig.~\ref{Fig2}~(d) that both quantities drop exponentially in the limit with $N\rightarrow 0$, yet with $|d_{\rm u}|^2$ vanishing exponentially faster than $\gamma$.

{\it Conclusion} -- We considered leaky modes supported by an all-dielectric system in the form of a diffraction grating placed on top of a Bragg reflector of finite thickness. We demonstrated that a unidirectionally guided resonance is pinned between two topologically protected critical coupling points. This results in stability of the unidirectionally guided resonance with respect to variation of parameters of the system given that the symmetry is preserved. The coupling asymmetry of the unidirectionally quided resonance can be characterized by the ratio between the square absolute value of the coupling constant to the radiation decay rate. The ratio is shown to drop exponentially with increasing the number of bilayers in the Bragg reflector. The results are confirmed by direct numerical simulations. We believe that the results presented pave a way to engineering unidirectionally guided resonances in nanophotonic structures as they lift the strict limits on fabrication precision. At the same time, the design proposed offers a window in parameter space which can be used for tuning the position of the unidirectionally guided resonance to a desired frequency and momentum. 

{\it Funding} --
This work was supported by the Russian Science Foundation under Grant No. 26-72-10043, https://rscf.ru/project/26-72-10043/
\bibliography{DNMaksimov}
\end{document}